\documentclass[10pt,reqno]{amsart}
\usepackage{bbm}
\usepackage{mathrsfs}
\usepackage{amsfonts} %%% i.e. use 12pt type
\usepackage[dvipsnames,usenames]{color}
\usepackage{graphicx,latexsym,bm,amsmath,amssymb,verbatim,multicol,lscape}
\newtheorem{thm}{Theorem} [section]
\newtheorem{lem}{Lemma}[section]

\newtheorem{cor}{Corollary}[section]

\newtheorem{con}{Conjecture}[section]
\theoremstyle{definition}
\newtheorem{defn}{Definition}[section]
\theoremstyle{remark}

\numberwithin{equation}{section}

\allowdisplaybreaks
\begin{document}
\title[]{on the parameters of codes generated by cyclotomic polynomials}
\author[H.K. Wei]{Huakai Wei}
\address{Mathematical College, Sichuan University,
Chengdu 610064, P.R. China}
\email{1810097@mail.nankai.edu.cn}
\author[S.F. Hong]{Shaofang Hong$^*$}
\address{Mathematical College, Sichuan University,
Chengdu 610064, P.R. China}
\email{sfhong@scu.edu.cn}

\begin{abstract}
Bhagat and Sarma studied in 2025 the parameters of the cyclic codes $\mathcal{C}_n$ 
and $\mathcal{C}_{n,1}$ generated by the cyclotomic polynomials $Q_n(x)$ and 
$Q_n(x)Q_1(x)$. Furthermore, they proposed two conjectures on the parameters of
the dual codes $\mathcal{C}_n^{\bot}$ and $\mathcal{C}_{n,1}^{\bot}$ of $\mathcal{C}_n$ 
and $\mathcal{C}_{n,1}$, respectively. In this paper, we make use of the properties 
of cyclotomic polynomials to show that both conjectures are true. More precisely,
we show that $\mathcal{C}_n^{\bot}$ has parameters $[n,\phi(n),2^{\omega(n)}]$,
and that $\mathcal{C}_{n,1}^{\bot}$ has parameters $[n,\phi(n)+1,2^{\omega(n)}]$
when $n$ is composite. Moreover, we also determine the weight enumerators of
$\mathcal{C}^{\bot}_n$ when $\omega(n)\le 2$.
\end{abstract}

\thanks{$^*$S.F. Hong is the corresponding author and was supported partially by National
Science Foundation of China \#12571007.}
%\subjclass[2020]{}

\maketitle

\section{Introduction}
Let $\mathbb{F}_q$ be the finite
field of $q$ elements, where $q=p^{m}$ with $p$ a prime and $m$ a positive integer.
Let $\widehat{\mathbb{F}_q}$ be the group of additive characters of $\mathbb{F}_q$.
Let $n\ge 1$ be an integer and $\langle n\rangle:=\{1,2,\cdots,n\}$. For any finite
set $A$, let $\left|A\right|$ denote the cardinality of $A$. 
Let ${\bf a}=(a_{1},\cdots,a_{n})$ and ${\bf b}=(b_{1}, \cdots, b_{n})$ be two 
vectors over $\mathbb{F}_q$. The {\it Hamming distance} between ${\bf a}$ and 
${\bf b}$ is defined as
$d({\bf a}, {\bf b}):=\left|\{i\in\langle n\rangle \mid a_{i}\neq b_{i}\}\right|$.
The {\it support set} ${\rm supp}({\bf a})$ of ${\bf a}\in\mathbb{F}_q^{n}$ is defined by
${\rm supp}({\bf a}):=\{i\in\langle n\rangle\mid a_{i}\neq0\}$.
The {\it Hamming weight} $w({\bf a})$ of ${\bf a}$ is defined as
$w({\bf a}):=d({\bf a}, {\bf 0})$. Then $w({\bf a})=\left|{\rm supp}({\bf a})\right|$.
The {\it minimum Hamming distance}, denoted by $d=d(\mathcal{C})$, of a code $\mathcal{C}\subseteq
\mathbb{F}_q^{n}$ is defined to be the smallest Hamming distance between distinct codewords.
An $[n,k,d]$ linear code $\mathcal{C}$ over $\mathbb{F}_q$ is a $k$-dimensional subspace
of the $n$-dimensional linear space $\mathbb{F}_q^n$ with minimum Hamming distance $d$.
Two linear codes $\mathcal{C}_1$ and $\mathcal{C}_2$ are {\it permutation equivalent}
provided there is a permutation of coordinates which sends $\mathcal{C}_1$ to $\mathcal{C}_2$.
The {\it dual code} $\mathcal{C}^{\bot}$ of the $[n,k]$ linear code $\mathcal{C}$ over 
$\mathbb{F}_q$ is defined by $\mathcal{C}^{\bot}:=\{{\bf c}^{\bot}\in\mathbb{F}_q^n\mid
\langle {\bf c},{\bf c}^{\bot}\rangle=0,\forall{\bf c}\in \mathcal{C}\}$,
where $\langle {\bf c},{\bf c}^{\bot}\rangle$ denotes the Euclidean
inner product of ${\bf c}$ and ${\bf c}^{\bot}$ over $\mathbb{F}_q$.
For any integer $i$ with $0\leq i\leq n$, let $A_{i}$
stand for the number of codewords in $\mathcal{C}$
with length $n$ and the Hamming weight $i$. Then the
{\it weight enumerator} of $\mathcal{C}$ is defined
to be the polynomial $1+A_{1}x+A_{2}x^{2}+\cdots+A_{n}x^{n}$.
For the basic definitions and properties of quadratic forms,
we refer the reader to \cite{[HP-CUP03],[LN-CUP97]}.

A linear code $\mathcal{C}$ is called a {\it linear complementary dual} (LCD) code if the
intersection of $\mathcal{C}$ and its dual code $\mathcal{C}^{\bot}$ is zero.
Carlet and Guilley \cite{[CG-AMC16]} showed that LCD codes have significant application value in
protecting communication against side-channel and fault injection attacks.
The $i$-th code symbol of a linear code $\mathcal{C}$ is said to have {\it locality} $r$
if $x_i$ in each codeword $x\in\mathcal{C}$ can be recovered by $r$ other coded symbols.
A linear code is said to have {\it locality} $r$ if every code symbol has locality at most $r$.
An $(n,k,d,r)$ {\it locally repairable code} (LRC) is a linear code of code length $n$,
dimension $k$, minimum distance $d$ and locality $r$ over $\mathbb{F}_q$.
In fact, LRCs have been successfully used in many practical distributed storage systems 
\cite{[DGWWR-IT10],[TZYP-CL19]}.

As an important type of linear codes, cyclic codes were
first studied by E. Prange \cite{[P-AFCRC57]} in 1957. We say that an $[n, k, d]$
code $\mathcal{C}$ over $\mathbb{F}_q$ is {\it cyclic}
if $(c_{0}, c_{1}, \cdots, c_{n-1})\in\mathcal{C}$ implies
that $(c_{n-1}, c_{0}, c_1, \cdots, c_{n-2})\in\mathcal{C}$.
We impose the restriction
$\gcd(n, q)=1$ and let $(x^{n}-1)$ be the ideal of
$\mathbb{F}_q[x]$ generated by $x^{n}-1\in\mathbb{F}_q[x]$.
Then all elements of the residue class ring
$\mathbb{F}_q[x]/(x^n-1)$ can be represented by polynomials
of degree less than $n$. Clearly, there is an isomorphism
$\varphi$ from $\mathbb{F}_q^{n}$ as a vector space over
$\mathbb{F}_q$ to $\mathbb{F}_q[x]/(x^n-1)$, defined by
\begin{align*}
\varphi: \mathbb{F}_q^{n}&\rightarrow\mathbb{F}_q[x]/(x^n-1)\notag\\
(c_{0}, c_{1}, \cdots, c_{n-1})&\mapsto c_{0}+c_{1}x+\cdots+c_{n-1}x^{n-1}.
\end{align*}
For convenience, we denote the elements of $\mathbb{F}_q[x]/(x^n-1)$
either as polynomials of degree no more than $n-1$ modulo $x^{n}-1$
or as vectors over $\mathbb{F}_q$. So we can interpret the linear code $\mathcal{C}$ with length $n$
as a subset of $\mathbb{F}_q[x]/(x^n-1)$. A linear code $\mathcal{C}$ is cyclic
if and only if $\mathcal{C}$ is an ideal of  $\mathbb{F}_q[x]/(x^n-1)$ \cite{[HP-CUP03],[LN-CUP97]}.
Noticing that every ideal of $\mathbb{F}_q[x]/(x^n-1)$ is principal,
every nonzero ideal $\mathcal{C}$ is generated
by the monic polynomial $g(x)$ of smallest degree in this ideal.
In order for the constructed cyclic codes to also possess the desirable properties of LCD codes,
Yang and Massey \cite{[YM-DM94]} determined necessary and sufficient conditions for a cyclic code to be an LCD code.

Suppose $n$ is a positive integer with $\gcd(n,q)=1$. Let $Q_n(x)$ be the $n$-th cyclotomic polynomial over
$\mathbb{F}_q$, that is
$$Q_n(x):=\prod_{1\le s\le n\atop \gcd(s,n)=1}(x-\zeta_n^s),$$
where $\zeta_n$ is a primitive $n$-th root of unity. Let $\mathcal{C}_n$ be the cyclic code generated
by $Q_n(x)$ and $\mathcal{C}_{n,1}$ be the cyclic code generated by $Q_n(x)Q_1(x)$. In 2025, Bhagat
and Sarma \cite{[BS-FFA25]} determined the parameters of both $\mathcal{C}_n$ and $\mathcal{C}_{n,1}$.
Moreover, they showed that the codes $\mathcal{C}_n, \mathcal{C}_{n,1}$ and their dual codes are
cyclic LRCs of unbounded length over the finite field $\mathbb{F}_q$ that are LCD as well \cite{[BS-FFA25]}.

\begin{thm}\cite{[BS-FFA25]}\label{Bhagat_Sarma_C}
Let $n>1$ be a positive integer such that $p\nmid n$.
Then the cyclic code $\mathcal{C}_n$ is a $q$-ary LCD code
with parameters $[n,n-\phi(n),\mathrm{lpf}(n)]$
and the cyclic code $\mathcal{C}_{n,1}$ is a $q$-ary LCD code
with parameters $[n,n-\phi(n)-1,2\times\mathrm{lpf}(n)]$,
where $\mathrm{lpf}(n)$ denotes the least prime factor of $n$.
\end{thm}

Bhagat and Sarma \cite{[BS-FFA25]} also obtained upper bounds on the minimum distance of both
$\mathcal{C}^{\bot}_n$ and $\mathcal{C}^{\bot}_{n,1}$ by constructing special codewords
with small Hamming weight. As usual, $\omega(n)$ denotes the number of distinct prime
factors of $n$. The result of Bhagat and Sarma can be stated as follows.

\begin{thm} \cite{[BS-FFA25]} \label{Bhagat_Sarma_C_bot}
Let $n>1$ be a positive integer such that $p\nmid n$.
Then the dual code $\mathcal{C}^{\bot}_n$ of $\mathcal{C}_n$ is a
$q$-ary $[n,\phi(n),\le 2^{\omega(n)}]$-code
and the dual code $\mathcal{C}^{\bot}_{n,1}$ of $\mathcal{C}_{n,1}$ is a
$q$-ary $[n,\phi(n)+1,\le 2^{\omega(n)}]$-code.
\end{thm}
They verified that the parameters of $\mathcal{C}_{n,1}^{\bot}$ are $[n,\phi(n)+1,2^{\omega(n)}]$
when $1< n \le 512$ and $2\le q\le 19$ and then made the following conjecture based on these facts:
\begin{con}\cite{[BS-FFA25]}
{\rm (i).} Let $n>1$ be an integer such that $\gcd(n, q)=1$. Then
$\mathcal{C}^{\bot}_n$ has parameters $[n,\phi(n),2^{\omega(n)}]$.

{\rm (ii).} Let $n$ be a composite number such that $\gcd(n, q)=1$. Then
$\mathcal{C}^{\bot}_{n,1}$ has parameters $[n,\phi(n)+1,2^{\omega(n)}]$.
\end{con}

In this paper, our main goal is to investigate Conjecture 1.1. In fact, we will make use
of the inductive method to prove that Conjecture 1.1 is true.
That is, we have the first main result of this paper as follows.
\begin{thm}\label{thm_main_1}
Each of the following is true.

{\rm (i).} If $n>1$ is an integer with $\gcd(n,q)=1$, then the cyclic code
$\mathcal{C}^{\bot}_n$ over $\mathbb{F}_q$ has parameters $[n,\phi(n),2^{\omega(n)}]$.

{\rm (ii).} If $n>1$ is a composite number with $\gcd(n,q)=1$, then the cyclic code
$\mathcal{C}^{\bot}_{n,1}$ over $\mathbb{F}_q$ has parameters $[n,\phi(n)+1,2^{\omega(n)}]$.
\end{thm}

Moreover, we explore the weight enumerators of $\mathcal{C}^{\bot}_n$.
In fact, we determine the weight enumerators of $\mathcal{C}^{\bot}_n$ for the case
$\omega(n)\le 2$. Let $\mathbb{Z}_{\ge 0}$ denote the set of all non-negative integers.
Then the second main result of this paper can be stated as the following.

\begin{thm}\label{thm_main_2}
Let $n>1$ be an integer such that $\gcd(n,q)=1$.

{\rm (i).} If $n=p_1^{r_1}$ with $p_1$ being a prime number and $r_1\ge 1$ being an integer,
then the weight enumerator $W_{\mathcal{C}^{\bot}_n}(z)$ of $\mathcal{C}^{\bot}_n$ is
$$W_{\mathcal{C}_n^{\bot}}(z)
=\Big( \frac{1}{q}\big( (1+(q-1)z)^{p_1}+(q-1)(1-z)^{p_1} \big) \Big)^{p_1^{r_1-1}}.$$

{\rm (ii).} If $n=p_1^{r_1}p_2^{r_2}$ with $p_1$ and $p_2$ being distinct prime numbers and
$r_1$ and $r_2$ being positive integers, then the weight enumerator
$W_{\mathcal{C}^{\bot}_n}(z)$ of $\mathcal{C}^{\bot}_n$ is
$$W_{\mathcal{C}^{\bot}_n}(z)=\Big( \frac{1}{q^{p_1+p_2}}\sum_{(u_1,...,u_q)\in\mathbb{Z}^q_{\ge 0}\atop u_1+\cdots+u_q=p_1}
\binom{p_1}{u_1,\cdots,u_q}\Big(\sum_{i=1}^{q}(1+(q-1)z)^{u_i}(1-z)^{p_1-u_i}\Big)^{p_2} \Big)^{p_1^{r_1-1}p_2^{r_2-1}}.$$
\end{thm}

This paper is organized as follows. In Section 2, we recall and show some preliminary lemmas
which are needed in the proofs of Theorems \ref{thm_main_1} and \ref{thm_main_2}.
Then in Sections 3 and 4, we present the proofs of Theorems \ref{thm_main_1} and \ref{thm_main_2}, 
respectively.

\section{Preliminary lemmas}
In this section, we first supply some preliminary lemmas which are needed in the
proof of Theorem \ref{thm_main_1}.

\begin{lem}\label{cyclotomic_recurrence}\cite{[LN-CUP97]}
Let $m$ be a prime number and $n$ be a positive integer. Then each of the following is true:

{\rm (i).} $Q_{nm}(x)=\frac{Q_n(x^m)}{Q_n(x)}$ if $n$ is not divisible by $m$.

{\rm (ii).} $Q_{nm}(x)=Q_n(x^m)$ if $n$ is divisible by $m$.
\end{lem}

\begin{lem}\label{cyclotomic_prod}\cite{[LN-CUP97]}
Let $n$ be a positive integer with $\gcd(n,q)=1$. Then $x^n-1=\prod_{d|n}Q_d(x)$.
\end{lem}

\begin{defn}
Let $m$ be a positive integer.
Let $\mathcal{C}$ be a linear code over $\mathbb{F}_q$.
Define $$\mathcal{C}(m,0):=\{(\mathbf{c}_1,\cdots,\mathbf{c}_m)\in\mathcal{C}^m\mid
\sum_{i=1}^{m}\mathbf{c}_i=\overrightarrow{\mathbf{0}}\}.$$
Then we say that $\mathcal{C}(m,0)$ is the {\it zero-sum code over $\mathcal{C}$ with size $m$}.
\end{defn}

\begin{lem}\label{lem_zerosum_code}
Let $m$ be a positive integer.
Let $\mathcal{C}$ be a linear code over $\mathbb{F}_q$.
Then $d(\mathcal{C}(m,0))=2d(\mathcal{C})$.
\end{lem}
\begin{proof}
On the one hand, notice that any nonzero codeword
$(\mathbf{c}_1,\cdots,\mathbf{c}_m)\in\mathcal{C}(m,0)$
contains at least two indexes $i$ and $j$ with $1\le i<j\le m$ such that
$\sum_{i=1}^{m}\mathbf{c}_i=\overrightarrow{\mathbf{0}}$.
Hence $$d(\mathcal{C}(m,0))\ge 2d(\mathcal{C}).$$

On the other hand, we can pick a codeword $\mathbf{c}\in\mathcal{C}$ such that $w(\mathbf{c})=d(\mathcal{C})$.
Let $\mathbf{c}(m,0):=(\mathbf{c},-\mathbf{c},0,\cdots,0)$. Then we have $$w(\mathbf{c}(m,0))=2w(\mathbf{c})=2d(\mathcal{C}).$$
Since $\mathbf{c}+(-\mathbf{c})=\overrightarrow{\mathbf{0}}$, we deduce that $\mathbf{c}(m,0)\in \mathcal{C}(m,0)$.
Thus $$d(\mathcal{C}(m,0))\le 2d(\mathcal{C}).$$

Combining two hands yields that $$d(\mathcal{C}(m,0))=2d(\mathcal{C}),$$
thereby completing the proof of Lemma \ref{lem_zerosum_code}.
\end{proof}

\begin{lem}(\cite{[HP-CUP03]}, Theorem 4.2.7)\label{cite_lem_generator_polynomial}
Let $\mathcal{C}$ be an $[n,k]$ cyclic code over $\mathbb{F}_q$ with generator polynomial $g(x)$.
Let $h(x)=\frac{x^n-1}{g(x)}=\sum_{i=0}^{k}h_ix^i$. Then the generator polynomial of $\mathcal{C}^{\bot}$ is
$g^{\bot}(x)=\frac{x^kh(x^{-1})}{h(0)}$.
\end{lem}

\begin{cor}\label{cor_generator_polynomial}
The generator polynomials of $\mathcal{C}^{\bot}_n$ and $\mathcal{C}^{\bot}_{n,1}$
are $g_n^{\bot}(x)=\frac{x^n-1}{Q_n(x)}$ and $g_{n,1}^{\bot}(x)=\frac{x^n-1}{(x-1)Q_n(x)}$, respectively.
\end{cor}
\begin{proof}
Notice that the generator polynomial of $\mathcal{C}_n$ and $\mathcal{C}_{n,1}$
are $Q_n(x)$ and $(x-1)Q_n(x)$, respectively.
Then by Theorem \ref{Bhagat_Sarma_C} and applying Lemma \ref{cite_lem_generator_polynomial}
to $\mathcal{C}=\mathcal{C}_n$ and $\mathcal{C}=\mathcal{C}_{n,1}$,
we deduce that the generator polynomial of $\mathcal{C}^{\bot}_n$ and $\mathcal{C}^{\bot}_{n,1}$
are 
$$g_n^{\bot}(x)=\frac{x^{n-\phi(n)}\frac{x^{-n}-1}{Q_n(x^{-1})}}{h(0)}=\frac{x^n-1}{Q_n(x)}$$
and 
$$g_{n,1}^{\bot}(x)=\frac{x^{n-\phi(n)-1}\frac{x^{-n}-1}{(x^{-1}-1)Q_n(x^{-1})}}{h(0)}=\frac{x^n-1}{(x-1)Q_n(x)},$$
respectively, thereby completes the proof of Corollary \ref{cor_generator_polynomial}.
\end{proof}

\begin{lem}\label{lem_square-free}
Let $m$ be a prime and $n>1$ be an integer with $\gcd(m,n)=\gcd(q,nm)=1$. Then
\begin{align}\label{eq2.1}
\mathcal{C}^{\bot}_{nm}=& \Big\{\sum_{i=0}^{m-1}x^iA_i(x^m)\mid
A_i(x)\in\mathcal{C}^{\bot}_n\ {\it for} \ 0\le i\le m-2,\notag\\
&A_{m-1}(x)\equiv -x^{m^{-1}-1}\sum_{i=0}^{m-2}x^{im^{-1}}A_i(x)\pmod{x^n-1}\Big\}
\end{align}
and
\begin{align}\label{eq2.2}
\mathcal{C}^{\bot}_{nm,1}=&\mathcal{C}^{\bot}_{nm}
\bigcup \biggl\{\sum_{i=0}^{m-1}x^iA_i(x^m)\mid A_i(x)\in \mathcal{C}^{\bot}_{n,1}
\setminus\mathcal{C}^{\bot}_n \ {\it for} \ 0\le i\le m-2,\notag\\
&A_0(1)=A_1(1)=\cdots=A_{m-2}(1),\notag\\
&A_{m-1}(x)\equiv x^{m^{-1}-1}
\Big(\frac{mA_0(1)(x^n-1)}{n(x-1)}-\sum_{i=0}^{m-2}x^{im^{-1}}A_i(x)\Big)\pmod{x^n-1}\biggr\},
\end{align}
where $m^{-1}$ stands for the multiplicative inverse of $m$ modulo $n$.
\end{lem}

\begin{proof}
(1). First of all, we show (2.1). For any nonzero codeword $\mathrm{c}(x)$ in
$\mathcal{C}^{\bot}_{nm}$, since the ring $\mathbb{F}_q[x]$ is a free module
over $\mathbb{F}_q[x^m]$ and the set $\{1,x,\cdots,x^{m-1}\}$ forms a basis,
we can uniquely write
$$\mathrm{c}(x)=\sum_{i=0}^{m-1}x^iA_i(x^m).$$

By Corollary \ref{cor_generator_polynomial}, we know that
the generator polynomial of $\mathcal{C}^{\bot}_{nm}$ is
$g_{nm}^{\bot}(x)=\frac{x^{nm}-1}{Q_{nm}(x)}$. Hence,
\begin{align}\label{eq11.1}
\frac{x^{nm}-1}{Q_{nm}(x)}\Big| \mathrm{c}(x).
\end{align}
Then from (\ref{eq11.1}) and Lemma \ref{cyclotomic_recurrence}, we deduce that
\begin{align}\label{eq11.2}
Q_n(x)\cdot\frac{x^{nm}-1}{Q_n(x^m)}\Big |\mathrm{c}(x).
\end{align}
By Corollary \ref{cor_generator_polynomial}, the generator polynomial of
$\mathcal{C}^{\bot}_n$ is $g_n^{\bot}(y):=\frac{y^n-1}{Q_n(y)}$.
Then (\ref{eq11.2}) implies that $\mathrm{c}(x)=u_{\mathrm{c}}(x)g_n^{\bot}(x^m)$
for some polynomial $u_{\mathrm{c}}(x)\in \mathbb{F}_q[x]$.
Now write $u_{\mathrm{c}}(x)=\sum_{i=0}^{m-1}x^iu_i(x^m)$. Then
$$\sum_{i=0}^{m-1}x^iu_i(x^m)g_n^{\bot}(x^m)=\sum_{i=0}^{m-1}x^iA_i(x^m).$$
Therefore $u_i(x^m)g_n^{\bot}(x^m)=A_i(x^m)$ for $i=0,1,\cdots,m-1$.
It follows that $g_n^{\bot}(y)| A_i(y)$ for $i=0,1,\cdots,m-1$, which also yields that
$A_i(y)\in \mathcal{C}^{\bot}_n$.
This shows that
$$\mathcal{C}^{\bot}_{nm}\subseteq\Big\{\sum_{i=0}^{m-1}x^iA_i(x^m)\mid
A_i(x)\in\mathcal{C}^{\bot}_n\ {\it for} \ 0\le i\le m-1\Big\}.$$

Finally, for any $m$ nonzero codewords $A_0(y),A_1(y),\cdots,A_{m-1}(y)$ in $\mathcal{C}^{\bot}_n$,
let $\mathrm{c}'(x):=\sum_{i=0}^{m-1}x^iA_i(x^m)$.
By Corollary \ref{cor_generator_polynomial}, we have
$\frac{y^{n}-1}{Q_{n}(y)}\Big | A_i(y)$ for $0\le i\le m-1$.
Consequently, $\frac{x^{nm}-1}{Q_{n}(x^m)}\Big|\mathrm{c}'(x)$.
It follows from Lemmas \ref{cyclotomic_recurrence}, \ref{cyclotomic_prod} and the condition $\gcd(m,n)=1$ that
$$\frac{x^{nm}-1}{Q_{n}(x^m)}
=\frac{\prod_{d|n}Q_d(x^m)}{Q_n(x^m)}
=\prod_{d|n\atop d\ne n}Q_d(x^m)
=\prod_{d|n\atop d\ne n}Q_{dm}(x)Q_d(x)
=\prod_{d|nm\atop d\ne n,nm}Q_d(x)$$
and
$$g_{nm}^{\bot}(x):=\frac{x^{nm}-1}{Q_{nm}(x)}
=\frac{\prod_{d|nm}Q_d(x)}{Q_{nm}(x)}
=\prod_{d|nm\atop d\ne nm}Q_d(x).$$
Thus $g_{nm}^{\bot}(x)| \mathrm{c}'(x)$ if and only if
\begin{align}\label{eq12.3}
Q_n(x)|\sum_{i=0}^{m-1} x^iA_i(x^m).
\end{align}
However, by Lemma \ref{cyclotomic_prod}, we deduce that
$$\frac{x^n-1}{Q_n(x)}=\prod_{d|n\atop d\ne n}Q_d(x)\Big|
\prod_{d|nm\atop d\ne n,nm}Q_d(x)=\frac{x^{nm}-1}{Q_{n}(x^m)}.$$
Thus (\ref{eq12.3}) holds if and only if
$$x^n-1=\mathrm{lcm}\Big(\frac{x^n-1}{Q_n(x)},Q_n(x)\Big)\Big|
\sum_{i=0}^{m-1} x^iA_i(x^m),$$
which holds if and only if
$$\sum_{i=0}^{m-1} x^iA_i(x^m)\equiv 0\pmod{x^n-1}.$$
Substitute $x$ by $x^{m^{-1}}$ in the ring $\mathbb{F}_q[x]/(x^n-1)$, we have
$$\sum_{i=0}^{m-1} x^{im^{-1}}A_i(x)\equiv 0\pmod{x^n-1}$$
Hence by a simple calculation, we know that (\ref{eq12.3}) holds if and only if
\begin{align}\label{eq12.4}
A_{m-1}(x)\equiv -x^{m^{-1}-1}\sum_{i=0}^{m-2}x^{im^{-1}}A_i(x) \pmod{x^n-1}.
\end{align}
Therefore, by (\ref{eq12.4}), we have
\begin{align*}
\mathcal{C}^{\bot}_{nm}=&\biggl\{\sum_{i=0}^{m-1}x^iA_i(x^m)\mid A_i(x)\in \mathcal{C}^{\bot}_n
\ {\it for} \ 0\le i\le m-2,\notag\\
&A_{m-1}(x)\equiv -x^{m^{-1}-1}\sum_{i=0}^{m-2}x^{im^{-1}}A_i(x)\pmod{x^n-1}\biggr\}.
\end{align*}
Hence (2.1) is proved.

(2). Now we turn our attention to the proof of (2.2). For this purpose,
for any nonzero codeword $\mathrm{c}(x)$ in $\mathcal{C}^{\bot}_{nm,1}$,
since the ring $\mathbb{F}_q[x]$ is a free module over $\mathbb{F}_q[x^m]$
and the set $\{1,x,\cdots,x^{m-1}\}$ forms a basis, we can uniquely write
$$\mathrm{c}(x)=\sum_{i=0}^{m-1}x^iA_i(x^m).$$
By Corollary \ref{cor_generator_polynomial}, we know that
the generator polynomial of $\mathcal{C}^{\bot}_{nm,1}$ is
$g_{nm,1}^{\bot}(x)=\frac{x^{nm}-1}{(x-1)Q_{nm}(x)}$. Hence
\begin{align}\label{eq1.1}
\frac{x^{nm}-1}{(x-1)Q_{nm}(x)}\Big| \mathrm{c}(x).
\end{align}
Then from (\ref{eq1.1}), Lemma \ref{cyclotomic_recurrence}
and the fact that $(x^m-1)Q_n(x^m)\mid (x^{nm}-1),$ we deduce that
\begin{align}\label{eq1.2}
Q_n(x)\cdot\frac{x^m-1}{x-1}\cdot\frac{x^{nm}-1}{(x^m-1)Q_n(x^m)}\Big |\mathrm{c}(x).
\end{align}
By Corollary \ref{cor_generator_polynomial}, the generator polynomial of
$\mathcal{C}^{\bot}_{n,1}$ is $g_{n,1}^{\bot}(y):=\frac{y^n-1}{(y-1)Q_n(y)}$.
Then (\ref{eq1.2}) implies that $\mathrm{c}(x)=u_{\mathrm{c}}(x)g_{n,1}^{\bot}(x^m)$
for some polynomial $u_{\mathrm{c}}(x)\in \mathbb{F}_q[x]$.
Now write $u_{\mathrm{c}}(x)=\sum_{i=0}^{m-1}x^iu_i(x^m)$. Then
$$\sum_{i=0}^{m-1}x^iu_i(x^m)g_{n,1}^{\bot}(x^m)=\sum_{i=0}^{m-1}x^iA_i(x^m).$$
Therefore $u_i(x^m)g_{n,1}^{\bot}(x^m)=A_i(x^m)$ for $i=0,1,\cdots,m-1$.
It follows that $g_{n,1}^{\bot}(y)| A_i(y)$ for $i=0,1,\cdots,m-1$, which also
yields that $A_i(y)\in \mathcal{C}^{\bot}_{n,1}$. This implies that
$$\mathcal{C}^{\bot}_{nm,1}\subseteq\Big\{\sum_{i=0}^{m-1}x^iA_i(x^m)\mid
A_i(x)\in\mathcal{C}^{\bot}_{n,1},i=0,1,\cdots,m-1\Big\}.$$

Finally, for any $m$ nonzero codewords $A_0(y),A_1(y),\cdots,A_{m-1}(y)$ in $\mathcal{C}^{\bot}_{n,1}$,
let $\mathrm{c}'(x):=\sum_{i=0}^{m-1}x^iA_i(x^m)$.
By Corollary \ref{cor_generator_polynomial}, we have
$\frac{y^{n}-1}{(y-1)Q_{n}(y)}\Big | A_i(y)$ for $i=0,1,\cdots,m-1$.
Consequently, $\frac{x^{nm}-1}{(x^m-1)Q_{n}(x^m)}\Big|\mathrm{c}'(x)$.
It follows from Lemmas \ref{cyclotomic_recurrence}, \ref{cyclotomic_prod} and the condition $\gcd(m,n)=1$ that
$$\frac{x^{nm}-1}{(x^m-1)Q_{n}(x^m)}
=\frac{\prod_{d|n}Q_d(x^m)}{Q_1(x^m)Q_n(x^m)}
=\prod_{d|n\atop d\ne 1,n}Q_d(x^m)
=\prod_{d|n\atop d\ne 1,n}Q_{dm}(x)Q_d(x)
=\prod_{d|nm\atop d\ne1,m,n,nm}Q_d(x)$$
and
$$g_{nm,1}^{\bot}(x):=\frac{x^{nm}-1}{(x-1)Q_{nm}(x)}
=\frac{\prod_{d|nm}Q_d(x)}{(x-1)Q_{nm}(x)}
=\prod_{d|nm\atop d\ne1,nm}Q_d(x).$$
Thus $g_{nm,1}^{\bot}(x)| \mathrm{c}'(x)$ if and only if
\begin{align}\label{eq2.3}
\frac{x^m-1}{x-1}=Q_m(x)\Big| \mathrm{c}'(x)
\end{align}
and
\begin{align}\label{eq2.4}
Q_n(x)|\mathrm{c}'(x).
\end{align}
Let $h(x):=\sum_{i=0}^{m-1} A_i(1)x^i$.
Since $\mathrm{c}'(x)=\sum_{i=0}^{m-1} x^iA_i(x^m)\equiv h(x)\pmod{x^m-1}$,
(\ref{eq2.3}) holds if and only if
$$\frac{x^m-1}{x-1}\Big |h(x).$$
Since $\deg(h(x))\le m-1$, it follows that (\ref{eq2.3}) holds if and only if
$h(x)=k_1\frac{x^m-1}{x-1}$ for some constant $k_1\in\mathbb{F}_q$.
This can be restated as: (\ref{eq2.3}) holds if and only if
\begin{align}\label{eq2.5}
A_0(1)=A_1(1)=\cdots=A_{m-1}(1).
\end{align}
Meanwhile, by Lemma \ref{cyclotomic_prod}, we deduce that
$$\frac{x^n-1}{(x-1)Q_n(x)}=\prod_{d|n\atop d\ne 1,n}Q_d(x)\Big|\prod_{d|nm\atop d\ne 1,m,n,nm}Q_d(x)=\frac{x^{nm}-1}{(x^m-1)Q_{n}(x^m)}.$$
Thus (\ref{eq2.4}) holds if and only if
$$\frac{x^n-1}{x-1}=\mathrm{lcm}\Big(\frac{x^n-1}{(x-1)Q_n(x)},Q_n(x)\Big)\Big|
\sum_{i=0}^{m-1} x^iA_i(x^m),$$
which holds if and only if
$$\sum_{i=0}^{m-1} x^iA_i(x^m)\equiv k_2\frac{x^n-1}{x-1}\pmod{x^n-1}$$
for some constant $k_2\in \mathbb{F}_q$.
Substitute $x$ by $x^{m^{-1}}$ in the ring $\mathbb{F}_q[x]/(x^n-1)$, we have
$$\sum_{i=0}^{m-1} x^{im^{-1}}A_i(x)\equiv k_2\frac{x^{nm^{-1}}-1}{x^{m^{-1}}-1}\equiv k_2\frac{x^n-1}{x-1}\pmod{x^n-1}$$
Hence by a simple calculation, we know that (\ref{eq2.4}) holds if and only if
\begin{align}\label{eq2.6}
A_{m-1}(x)\equiv x^{m^{-1}-1}\Big(k_2\frac{x^n-1}{x-1}-\sum_{i=0}^{m-2}x^{im^{-1}}A_i(x)\Big) \pmod{x^n-1}.
\end{align}
However, by (\ref{eq2.5}) and putting $x=1$ in (\ref{eq2.6}), $k_2$ must be $\frac{mA_0(1)}{n}$.
Therefore, by combining (\ref{eq2.5}) and (\ref{eq2.6}), we have
\begin{align*}
\mathcal{C}^{\bot}_{nm,1}=&\biggl\{\sum_{i=0}^{m-1}x^iA_i(x^m)\mid A_i(x)\in \mathcal{C}^{\bot}_{n,1}
\ {\it for} \ 0\le i\le m-2,\notag\\
&A_0(1)=A_1(1)=\cdots=A_{m-2}(1),A_{m-1}(x)\equiv x^{m^{-1}-1}\notag\\
&\Big(\frac{mA_0(1)(x^n-1)}{n(x-1)}-\sum_{i=0}^{m-2}x^{im^{-1}}A_i(x)\Big)\pmod{x^n-1}\biggr\}.
\end{align*}
Noticing that $A_i(1)=0$ if and only if $A_i(x)\in \mathcal{C}^{\bot}_n$ for $0\le i\le m-1$,
we can restate this formula as the following disjoint union:
\begin{align*}
\mathcal{C}^{\bot}_{nm,1}=&\Big\{\sum_{i=0}^{m-1}x^iA_i(x^m)\mid
A_i(x)\in\mathcal{C}^{\bot}_n\ {\it for} \ 0\le i\le m-2,\\
&A_{m-1}(x)\equiv -x^{m^{-1}-1}\sum_{i=0}^{m-2}x^{im^{-1}}A_i(x)\pmod{x^n-1}\Big\}\\
\bigcup& \biggl\{\sum_{i=0}^{m-1}x^iA_i(x^m)\mid A_i(x)\in \mathcal{C}^{\bot}_{n,1}
\setminus\mathcal{C}^{\bot}_n\ {\it for} \ 0\le i\le m-2,\notag\\
&A_0(1)=A_1(1)=\cdots=A_{m-2}(1),A_{m-1}(x)\equiv x^{m^{-1}-1}\notag\\
&\Big(\frac{mA_0(1)(x^n-1)}{n(x-1)}-\sum_{i=0}^{m-2}x^{im^{-1}}A_i(x)\Big)\pmod{x^n-1}\biggr\}
\end{align*} as desired. So (2.2) is proved.

The proof of Lemma \ref{lem_square-free} is complete.
\end{proof}

\begin{cor}\label{cor_square_free}
Let $m$ be a prime and $n>1$ be an integer such that $\gcd(m,n)=\gcd(q,nm)=1$.
Then $\mathcal{C}^{\bot}_{nm}$ is permutation equivalent to $\mathcal{C}^{\bot}_{n}(m,0)$.
Furthermore, $d(\mathcal{C}^{\bot}_{nm})=2d(\mathcal{C}^{\bot}_n)$.
\end{cor}

\begin{proof}
Let $S:=\{0,1,\cdots,nm-1\}$ be the coordinate set of $\mathcal{C}^{\bot}_{nm}$.
We define a map $\pi: S\to S$ as follows:
for any $i\in S$, we write $i=rm+j$ ($0\le r<n$ and $0\le j<m$),
$$\pi(i)=jn+\langle r+jm^{-1}\rangle_{\pmod{n}},$$
where $\langle r+jm^{-1}\rangle_{\pmod{n}}$ denotes
the least nonnegative residue of $r+jm^{-1}$ modulo $n$.
It is clear that $\pi$ is a permutation and
$$\pi^{-1}(x)=\langle y-sm^{-1}\rangle_{\pmod{n}}\cdot m+s$$
by writing $x=sn+y$ ($0\le s<m$ and $0\le y<n$).

First, for any $\mathbf{c}(x)\in \mathcal{C}^{\bot}_{nm}$,
by Lemma \ref{lem_square-free}, we can write $\mathbf{c}(x)=\sum_{i=0}^{m-1}x^iA_i(x^m)$,
where $A_i(x)\in\mathcal{C}^{\bot}_n$ for $0\le i<m$.
Then we have $$\pi(\mathbf{c}(x))=(A_0'(x),\cdots,A_{m-1}'(x)),$$
where $A_i'(x):=\langle x^{im^{-1}}A_i(x)\rangle_{\pmod{x^n-1}}$ for $0\le i<m$
and $\langle f(x)\rangle_{\pmod{x^n-1}}$ denotes
the residue polynomial with degree less than $n$ of $f(x)$ modulo $x^n-1$.
Since $\mathcal{C}^{\bot}_n$ is a cyclic code and $A_i(x)\in \mathcal{C}^{\bot}_n$,
we deduce that $A_i'(x)\in \mathcal{C}^{\bot}_n$ for $0\le i<m$,
from which it follows that $\pi(\mathbf{c}(x))\in {\mathcal{C}^{\bot}_n}^m$.
Applying Lemma \ref{lem_square-free} gives that
$\sum_{i=0}^{m-1} A_i'(x)= \mathbf{0}$, which yields that
$\pi(\mathbf{c}(x))\in \mathcal{C}^{\bot}_n(m,0)$.
Thus,
$$\pi(\mathcal{C}^{\bot}_{nm})\subseteq \mathcal{C}^{\bot}_n(m,0).$$

Conversely, for any $\mathbf{c}'(x)=(B_0(x), \cdots,B_{m-1}(x))\in \mathcal{C}^{\bot}_{n}(m,0)$,
$$\pi^{-1}(\mathbf{c}'(x))=\sum_{i=0}^{m-1}x^iB_i'(x^m),$$
where $$B_i'(x)=\langle x^{(n-i)m^{-1}}B_i(x)\rangle_{\pmod{x^n-1}}\ {\rm for}\ 0\le i<m.$$
Since $\mathcal{C}^{\bot}_n$ is a cyclic code and $B_i(x)\in \mathcal{C}^{\bot}_n$,
we deduce that $B_i'(x)\in \mathcal{C}^{\bot}_n$ for $0\le i<m$.
Then Lemma \ref{lem_square-free} gives that
$$\pi^{-1}(\mathbf{c}'(x))\in\mathcal{C}^{\bot}_{nm},$$
which implies that
$$\mathcal{C}^{\bot}_{n}(m,0)=\pi(\pi^{-1}(\mathcal{C}^{\bot}_{n}(m,0)))\subseteq\pi(\mathcal{C}^{\bot}_{nm}).$$

Therefore, by combining the two inclusions, $$\pi(\mathcal{C}^{\bot}_{nm})=\mathcal{C}^{\bot}_{n}(m,0).$$
In other words, $\mathcal{C}^{\bot}_{nm}$ is permutation equivalent to
$\mathcal{C}^{\bot}_{n}(m,0)$ under $\pi$.
It then follows from Lemma \ref{lem_zerosum_code} that $d(\mathcal{C}^{\bot}_{nm})=2d(\mathcal{C}^{\bot}_n)$.

This concludes the proof of Corollary \ref{cor_square_free}.
\end{proof}

\begin{lem}\label{lem_non-square-free}
Let $m$ be a prime and $n>1$ be an integer such that $\gcd(q,nm)=1$ and $m\mid n$. Then
\begin{align*}
\mathcal{C}^{\bot}_{nm}=&\Big\{\sum_{i=0}^{m-1}x^iA_i(x^m)\mid
A_i(x)\in\mathcal{C}^{\bot}_n\ {\it for} \ 0\le i\le m-1\Big\}.
\end{align*}
and
\begin{align*}
\mathcal{C}^{\bot}_{nm,1}=&\mathcal{C}^{\bot}_{nm}
\cup\biggl\{\sum_{i=0}^{m-1}x^iA_i(x^m)\mid A_i(x)\in \mathcal{C}^{\bot}_{n,1}
\setminus\mathcal{C}^{\bot}_n\ {\it for} \ 0\le i\le m-1,\notag\\
&A_0(1)=A_1(1)=\cdots=A_{m-1}(1)\biggr\}.
\end{align*}
\end{lem}

\begin{proof}
Since the proof is similar to that of Lemma \ref{lem_square-free}, we omit the details.
\end{proof}

\begin{cor}\label{cor_non-square-free}
Let $m$ be a prime and $n>1$ be an integer such that $\gcd(q,nm)=1$ and $m\mid n$.
Then $d(\mathcal{C}^{\bot}_{nm})=d(\mathcal{C}^{\bot}_n)$.
\end{cor}
\begin{proof}
By Lemma \ref{lem_non-square-free}, we can easily see that any codeword in $\mathcal{C}^{\bot}_{nm}$
is a combination of $m$ codewords in $\mathcal{C}^{\bot}_n$, thereby proving Corollary \ref{cor_non-square-free}.
Lemma \ref{cor_non-square-free} is proved.
\end{proof}

In the rest of this section, we present several lemmas that are needed
in the proofs of Theorems \ref{thm_main_2}.

\begin{defn}
Let $\mathcal{C}$ be a linear code with length $n$ over $\mathbb{F}_q$.
Define $$W_{\mathcal{C}}(\chi,z):=\sum_{\mathbf{c}\in\mathcal{C}}\chi(\mathbf{c})z^{w(\mathbf{c})},$$
where $\chi$ is an additive character of $\mathbb{F}_q^n$.
Then we say that $W_{\mathcal{C}}(\chi,z)$ is the {\it weight enumerator of $\mathcal{C}$ associated to $\chi$}.
\end{defn}
Obviously, $W_{\mathcal{C}}(\chi_0,z)$ is equal to the classical weight enumerator $W_{\mathcal{C}}(z)$
of $\mathcal{C}$, where $\chi_0$ is the trivial character.

Now we give the recurrence relation between the weight enumerator of $\mathcal{C}^{(m)}_{\sum=0}$ and $\mathcal{C}$.
\begin{lem}\label{lem_recurrence}
Let $m$ be a positive integer.
Let $\mathcal{C}$ be a linear code over $\mathbb{F}_q$ with length $n$.
Let $\mathcal{C}^{(m)}_{\sum=0}$ be the zero-sum code over $\mathcal{C}$ with size $m$.
For any additive character $\chi$ of $\mathbb{F}_q^{mn}$ and codeword
$\mathbf{c}=(\mathbf{c}_1,\cdots,\mathbf{c}_m)\in\mathcal{C}^{(m)}_{\sum=0}$,
since $\widehat{\mathbb{F}_q^{mn}}\cong {\widehat{\mathbb{F}_q^{n}}}^m$,
we can write $$\chi=(\chi_1,\cdots,\chi_m)\in {\widehat{\mathbb{F}_q^{n}}}^m.$$
Then $$W_{\mathcal{C}^{(m)}_{\sum=0}}(\chi,z)=\frac{1}{q^n}\sum_{\psi\in\widehat{\mathbb{F}_q^n}}\prod_{i=1}^m
W_{\mathcal{C}}(\psi\chi_i,z).$$
\end{lem}
\begin{proof} We have
\begin{align*}
W_{\mathcal{C}^{(m)}_{\sum=0}}(\chi,z)
=&\sum_{\mathbf{c}\in\mathcal{C}}\chi(\mathbf{c})z^{w(\mathbf{c})}\\
=&\frac{1}{q^n}\sum_{\mathbf{c}_1,\cdots,\mathbf{c}_m\in\mathbb{F}_q^n}
\sum_{\psi\in\widehat{\mathbb{F}_q^n}}\prod_{i=1}^m\psi(\mathbf{c}_i)
\chi_i(\mathbf{c}_i)z^{w(\mathbf{c}_i)}\\
=&\frac{1}{q^n}\sum_{\psi\in\widehat{\mathbb{F}_q^n}}\prod_{i=1}^m
W_{\mathcal{C}}(\psi\chi_i,z)
\end{align*}
as required. So Lemma \ref{lem_recurrence} is proved.
\end{proof}

\section{Proof of Theorem \ref{thm_main_1}}
In this section, we give the proof of Theorem \ref{thm_main_1}.
Since Bhagat and Sarma \cite{[BS-FFA25]} have calculated the code lengths and dimensions of $\mathcal{C}^{\bot}_{n}$
and $\mathcal{C}^{\bot}_{n,1}$, we just need to determine the minimum Hamming distances of $\mathcal{C}^{\bot}_{n}$
and $\mathcal{C}^{\bot}_{n,1}$ here.\\

{\it Proof of Theorem \ref{thm_main_1}.}
Firstly, we consider the parameters of $\mathcal{C}^{\bot}_{n}$ for all square-free integer $n$ with $\gcd(n,q)=1$.
The proof of this part goes by induction on $\omega(n)$.
When $n$ is a prime, Bhagat and Sarma \cite{[BS-FFA25]} have proved that $d(\mathcal{C}^{\bot}_n)=2$.
Suppose $d(\mathcal{C}^{\bot}_n)=2^{\omega(n)}$ for all square-free integer $n$ with $\omega(n)=k$.
Then for any square-free integer $n'$ with $\omega(n)=k+1$, write $n'=nm$, where $\omega(n)=k$.
Applying Corollary \ref{cor_square_free}, we have $d(\mathcal{C}^{\bot}_{nm})=2^{k+1}$,
which yields that $d(\mathcal{C}^{\bot}_{n'})=2^{\omega(n')}$
for all square-free integer $n'$ with $\omega(n')=k+1$.
Consequently, we get
\begin{align}\label{eq_C_n}
d(\mathcal{C}^{\bot}_n)=2^{\omega(n)}
\end{align}
for all square-free integer $n$ with $\gcd(n,q)=1$ by induction.

Secondly, we consider the parameters of $\mathcal{C}^{\bot}_{n,1}$ for all square-free composite integer $n$ with $\gcd(n,q)=1$.
The proof of this part goes by induction on $\omega(n)$.
When $\omega(n)=2$, Bhagat and Sarma \cite{[BS-FFA25]} have proved that $d(\mathcal{C}^{\bot}_{n,1})=4$.
Suppose $d(\mathcal{C}^{\bot}_{n,1})=2^{\omega(n)}$ for all square-free integer $n$ with $\omega(n)=k$.
Then for any square-free integer $n'$ with $\omega(n)=k+1$, we can write $n'=nm$, where $\omega(n)=k$.
Applying Lemma \ref{lem_square-free}, we have $\mathcal{C}^{\bot}_{n',1}=\mathcal{C}^{\bot}_{n'}\cup S$,
where
\begin{align*}
S=&\biggl\{\sum_{i=0}^{m-1}x^iA_i(x^m)\mid A_i(x)\in \mathcal{C}^{\bot}_{n,1}
\setminus\mathcal{C}^{\bot}_n\ {\it for} \ 0\le i\le m-2,\notag\\
&A_0(1)=A_1(1)=\cdots=A_{m-2}(1),A_{m-1}(x)\equiv x^{m^{-1}-1}\notag\\
&\Big(\frac{mA_0(1)(x^n-1)}{n(x-1)}-\sum_{i=0}^{m-2}x^{im^{-1}}A_i(x)\Big)\pmod{x^n-1}\biggr\}.
\end{align*}
It follows from the fact that any codeword in $S$ is a combination of $m$ nonzero codewords in $\mathcal{C}^{\bot}_{n,1}$
that $$\min_{\mathbf{c}\in S}w(\mathbf{c})\ge m\times d(\mathcal{C}^{\bot}_{n,1})\ge 2d(\mathcal{C}^{\bot}_{n,1})= 2^{k+1}.$$

However, we know that $d(\mathcal{C}^{\bot}_{n'})=2^{k+1}$ by (\ref{eq_C_n}), so
$$d(\mathcal{C}^{\bot}_{n',1})=\min\{d(\mathcal{C}^{\bot}_{n'}),\min_{\mathbf{c}\in S}w(\mathbf{c})\}=2^{k+1}.$$
Consequently, we get that
\begin{align}\label{eq_C_n,1}
d(\mathcal{C}^{\bot}_{n,1})=2^{\omega(n)}
\end{align}
for all composite square-free integer $n$ with $\gcd(n,q)=1$ by induction.

Thirdly, we consider the parameters of $\mathcal{C}^{\bot}_{n}$ for all positive integer $n$ with $\gcd(n,q)=1$.
Let the prime factorization of $n$ be $n=\prod_{i=1}^{r}p_i^{\alpha_i}$, $\mathrm{rad}(n):=\prod_{i=1}^{r}p_i$
and $\Delta(n):=\Omega(n)-\omega(n)$, where $\Omega(n):=\sum_{i=1}^{r}\alpha_i$.
The proof of this part goes by induction on $\Delta(n)$.
When $\Delta(n)=0$, by (\ref{eq_C_n}), we have
$$d(\mathcal{C}^{\bot}_n)=d(\mathcal{C}^{\bot}_{\mathrm{rad}(n)})=2^{\omega(\mathrm{rad}(n))}=2^{\omega(n)}.$$
Suppose $d(\mathcal{C}^{\bot}_{n,1})=2^{\omega(n)}$ for any $n$ such that $\Delta(n)=k$.
For any positive integer $n'$ such that $\gcd(n',q)=1$ and $\Delta(n')=k+1$,
we can write $n'=nm$, where $\Delta(n)=k$ and $m\mid n$.
Then Corollary \ref{cor_non-square-free} tells us that
$$d(\mathcal{C}^{\bot}_{n'})=d(\mathcal{C}^{\bot}_{n})=2^{\omega(n)}=2^{\omega(n')}.$$
It then follows that
\begin{align}\label{eq_C_n_non_square_free}
d(\mathcal{C}^{\bot}_{n})=2^{\omega(n)}
\end{align}
for all positive integer $n$ such that $\gcd(n,q)=1$ by induction.

Finally, we consider the parameters of $\mathcal{C}^{\bot}_{n,1}$ for all composite integer $n$ with $\gcd(n,q)=1$.
Let the prime factorization of $n$ be $n=\prod_{i=1}^{r}p_i^{\alpha_i}$.
The proof of this part goes by induction on $\Delta(n)$.
When $\Delta(n)=0$, by (\ref{eq_C_n,1}), we have
$$d(\mathcal{C}^{\bot}_{n,1})=d(\mathcal{C}^{\bot}_{\mathrm{rad}(n),1})=2^{\omega(\mathrm{rad}(n))}=2^{\omega(n)}.$$
Suppose $d(\mathcal{C}^{\bot}_{n,1})=2^{\omega(n)}$ for any $n$ such that $\Delta(n)=k$.
For any composite integer $n'$ such that $\gcd(n',q)=1$ and $\Delta(n')=k+1$,
we can write $n'=nm$, where $\Delta(n)=k$ and $m\mid n$. Applying Lemma \ref{lem_non-square-free}, we get that
$\mathcal{C}^{\bot}_{n',1}=\mathcal{C}^{\bot}_{n'}\cup S$, where
\begin{align*}
S=&\biggl\{\sum_{i=0}^{m-1}x^iA_i(x^m)\mid A_i(x)\in \mathcal{C}^{\bot}_{n,1}
\setminus\mathcal{C}^{\bot}_n\ {\it for} \ 0\le i\le m-1,\\
&A_0(1)=A_1(1)=\cdots=A_{m-1}(1)\biggr\}.
\end{align*}
By noticing that any codeword in $S$ is a combination of $m$ nonzero codewords in $\mathcal{C}^{\bot}_{n,1}$,
we have $$\min_{\mathbf{c}\in S}w(\mathbf{c})\ge md(\mathcal{C}^{\bot}_{n,1})> d(\mathcal{C}^{\bot}_{n,1})=2^{\omega(n)}=2^{\omega(n')}.$$
Hence, by combining (\ref{eq_C_n_non_square_free}), we get
$$d(\mathcal{C}^{\bot}_{n',1})=\min\{d(\mathcal{C}^{\bot}_{n'}),\min_{\mathbf{c}\in S}w(\mathbf{c})\}=2^{\omega(n')}.$$
It then follows that $d(\mathcal{C}^{\bot}_{n,1})=2^{\omega(n)}$ for all composite integer $n$
such that $\gcd(n,q)=1$ by induction.

This completes the proof of Theorem \ref{thm_main_1}. \hfill$\Box$

\section{Proof of Theorem \ref{thm_main_2}}
In this section, we give the proof of Theorem \ref{thm_main_2}.\\

{\it Proof of Theorem \ref{thm_main_2}.}
(i). If $\omega(n)=1$, let the prime factorization of $n$ be $n=p_1^{\alpha_1}$.
Obviously, the generator polynomial of the cyclic code $\mathcal{C}_{p_1}^{\bot}$ is
$g(x)=x-1$. Thus $\mathcal{C}_{p_1}^{\bot}$ is permutation equivalent to
the zero-sum code $\mathbb{F}_q(p_1,0)$.
For any $\chi\in\widehat{\mathbb{F}_q^{p_1}}$,
since $\widehat{\mathbb{F}_q^{p_1}}\cong {\widehat{\mathbb{F}_q}}^{p_1}$,
we can write $\chi=(\chi_1,\cdots,\chi_{p_1})$, where $\chi_1,\cdots,\chi_{p_1}\in\widehat{\mathbb{F}_q}$.
Applying Lemma \ref{lem_recurrence} to $\mathcal{C}=\mathbb{F}_q$ and $m=p_1$, we have
the weight enumerator $W_{\mathcal{C}_{p_1}^{\bot}}(\chi,z)$ of $\mathcal{C}_{p_1}^{\bot}$
and $\chi$ is
\begin{align*}
W_{\mathcal{C}_{p_1}^{\bot}}(\chi,z)
=&\frac{1}{q}\sum_{\psi\in\widehat{\mathbb{F}_q}}\prod_{i=1}^{p_1}W_{\mathbb{F}_q}(\psi\chi_i,z)\\
=&\frac{1}{q}\sum_{\psi\in\widehat{\mathbb{F}_q}}\prod_{i=1}^{p_1}(\sum_{c\in\mathbb{F}_q}\psi\chi_i(c)z^{|c|})\\
=&\frac{1}{q}\sum_{\psi\in\widehat{\mathbb{F}_q}}\prod_{i=1}^{p_1}(1+(q-1)z)^{N_{\chi_i}(\psi)}(1-z)^{p_1-N_{\chi_i}(\psi)},
\end{align*}
where $N_{\chi}(\psi):=|\{i\in\langle p_1\rangle\mid \chi_i=\psi^{-1}\}|$.
Therefore, the weight enumerator $W_{\mathcal{C}^{\bot}_{p_1}}(z)$ of $\mathcal{C}^{\bot}_{p_1}$ is
$$W_{\mathcal{C}^{\bot}_{p_1}}(z)=W_{\mathcal{C}_{p_1}^{\bot}}(\chi_0,z)
=\frac{1}{q}\big( (1+(q-1)z)^{p_1}+(q-1)(1-z)^{p_1} \big).$$
It then follows from Lemma \ref{lem_non-square-free} that
the weight enumerator $W_{\mathcal{C}_n^{\bot}}(z)$ of $\mathcal{C}_n^{\bot}$ is
$$W_{\mathcal{C}_n^{\bot}}(z)=(W_{\mathcal{C}^{\bot}_{p_1}}(z))^{p_1^{r_1-1}}
=\Big( \frac{1}{q}\big( (1+(q-1)z)^{p_1}+(q-1)(1-z)^{p_1} \big) \Big)^{p_1^{r_1-1}},$$
thereby yields (i). Part (i) is proved.

(ii). If $\omega(n)=2$, let the prime factorization of $n$ be $n=p_1^{r_1}p_2^{r_2}$.
For any $\chi'\in\widehat{\mathbb{F}_q^{p_1p_2}}$,
since $\widehat{\mathbb{F}_q^{p_1p_2}}\cong {\widehat{\mathbb{F}_q^{p_1}}}^{p_2}$,
we can write $\chi'=(\chi'_1,\cdots,\chi'_{p_2})$, where $\chi'_1,\cdots,\chi'_{p_2}\in\widehat{\mathbb{F}_q^{p_1}}$.
Applying Lemma \ref{lem_recurrence} to $\mathcal{C}=\mathcal{C}_{p_1}^{\bot}$ and $m=p_2$, we have
\begin{align*}
W_{\mathcal{C}^{\bot}_{p_1p_2}}(\chi',z)
=& \frac{1}{q^{p_1}}\sum_{\psi\in\widehat{\mathbb{F}_q^{p_1}}}\prod_{i=1}^{p_2}
W_{\mathcal{C}^{\bot}_{p_1}}(\psi\chi'_i,z)\\
=&\frac{1}{q^{p_1}}\sum_{\psi\in\widehat{\mathbb{F}_q^{p_1}}}\prod_{i=1}^{p_2}
\frac{1}{q}\sum_{\psi'\in\widehat{\mathbb{F}_q}}
(1+(q-1)z)^{N_{\psi\chi'_i}(\psi')}(1-z)^{p_1-N_{\psi\chi'_i}(\psi')}\\
=&\frac{1}{q^{p_1+p_2}}\sum_{\psi\in\widehat{\mathbb{F}_q^{p_1}}}\prod_{i=1}^{p_2}
\sum_{\psi'\in\widehat{\mathbb{F}_q}}
(1+(q-1)z)^{N_{\psi\chi'_i}(\psi')}(1-z)^{p_1-N_{\psi\chi'_i}(\psi')},
\end{align*}
where $N_{\chi}(\psi):=|\{i\in\langle p_2\rangle\mid \chi_i=\psi^{-1}\}|$.

Consequently, the weight enumerator $W_{\mathcal{C}^{\bot}_{p_1p_2}}(z)$ of $\mathcal{C}^{\bot}_{p_1p_2}$ is
\begin{align*}
W_{\mathcal{C}^{\bot}_{p_1p_2}}(z)
=&W_{\mathcal{C}^{\bot}_{p_1p_2}}(\chi_0,z)\\
=&\frac{1}{q^{p_1+p_2}}\sum_{\psi\in\widehat{\mathbb{F}_q^{p_1}}}
\Big(\sum_{\psi'\in\widehat{\mathbb{F}_q}}
(1+(q-1)z)^{N_{\psi}(\psi')}(1-z)^{p_1-N_{\psi}(\psi')}\Big)^{p_2}\\
=&\frac{1}{q^{p_1+p_2}}\sum_{u_1+\cdots+u_q=p_1}
\binom{p_1}{u_1,\cdots,u_q}\big(\sum_{i=1}^{q}(1+(q-1)z)^{u_i}(1-z)^{p_1-u_i}\big)^{p_2}.
\end{align*}
It then follows from Lemma \ref{lem_non-square-free} that
$W_{\mathcal{C}^{\bot}_n}(z)=(W_{\mathcal{C}^{\bot}_{p_1p_2}}(z))^{p_1^{r_1-1}p_2^{r_2-1}}$,
thereby yields (ii). So part (ii) is proved.

This finishes the proof of Theorem \ref{thm_main_2}. \hfill$\Box$

\bibliographystyle{amsplain}

\end{document}